\documentclass[twocolumn]{aastex701}

\usepackage{amsmath,amssymb}
\usepackage{graphicx}
\usepackage{booktabs}

\newcommand{\Ms}{M_{\star}}
\newcommand{\Mdm}{M_{\rm DM}}
\newcommand{\Reff}{R_{\rm e}}

\begin{document}

\title{Enclosed Dark Matter Mass and the Stellar Mass-to-Size Ratio in Nearby Galaxies}

\author{Zhicheng He}
\affiliation{Department of Astronomy, University of Science and Technology of China, Hefei, Anhui 230026, China}
\email[show]{zcho@ustc.edu.cn}

\author{Enci Wang}
\affiliation{Department of Astronomy, University of Science and Technology of China, Hefei, Anhui 230026, China}
\email[show]{ecwang16@ustc.edu.cn}

\author{Yu Rong}
\affiliation{Department of Astronomy, University of Science and Technology of China, Hefei, Anhui 230026, China}
\email[show]{rongyua@ustc.edu.cn}

\begin{abstract}
Stellar mass is commonly used to compare the dark matter content of galaxies, but how much does galaxy size tell us about the dark matter
mass enclosed within a fixed physical radius? Using published dynamical mass estimates for 136 nearby galaxies, we compare stellar mass \(M_*\),
effective radius \(R_e\), and their ratio \(M_*/R_e\) as predictors of enclosed dark matter mass. At each of the four apertures (2, 5, 10, and
20~kpc), \(M_*/R_e\) has the largest sample Spearman coefficient (\(\rho_{\rm S}=0.288\)--\(0.460\)). After controlling for \(M_*\),
\(M_*/R_e\) remains positively associated with enclosed dark matter mass at all four apertures (partial Spearman \(\rho=0.200\)--\(0.238\)).
The residual correlation with \(M_*\) after controlling for \(M_*/R_e\) is close to zero (\(|\rho|\leq0.065\)). The unconditioned log--log fits
are consistent with a common slope of \(0.272\) across the four apertures (95\% bootstrap interval \(0.160\)--\(0.389\)). An Einasto
template combines the aperture fits into a continuous estimate of the typical enclosed dark matter mass over 2--20~kpc, with its normalization
scaling as \((M_*/R_e)^{0.272}\). The observed size dependence at fixed stellar mass provides a benchmark for testing how galaxy formation
models link stellar structure to the inner dark matter distribution.

\end{abstract}


\section{Introduction}\label{sec:intro}

The dark matter (DM) distribution within galaxies is commonly inferred by combining stellar dynamics, strong lensing, and extended kinematic tracers. These measurements established that central DM fractions and total density profiles vary systematically across galaxy populations, while also highlighting sensitivity to stellar mass-to-light ratios and dynamical assumptions \citep{Moore1994,FloresPrimack1994,Oh2011,SofueRubin2001,Napolitano2010,Tortora2010,Auger2010,Cappellari2008,Cappellari2013}. For early-type galaxies, Tortora et al. (2010) found that at fixed stellar mass, larger galaxies have larger central DM fractions and lower mean DM densities; the SPIDER analysis of $\sim4500$ galaxies found that central DM fractions within $R_e$ correlate with both effective radius and velocity dispersion and anticorrelate with central stellar density \citep{Tortora2010,Tortora2012}. Subsequent integral-field and orbit-based studies extended these relations and documented their dependence on the adopted IMF, aperture, and dynamical method \citep{Cappellari2011,Cappellari2013,Cappellari2015,Santucci2022,Jin2020,Zhu2024}.

Galaxy size is also a theoretically motivated variable. At fixed stellar mass, a larger galaxy places a larger fraction of its stellar-scale aperture in the surrounding halo, raising the DM fraction measured within that aperture. IllustrisTNG predicts substantial size-related scatter in DM fractions at fixed stellar mass, and its evolution in aperture DM fraction is strongly linked to galaxy-size growth \citep{Lovell2018,Pillepich2018}. Hydrodynamical simulations further show that feedback, halo response, and mass assembly reshape the DM profile \citep{Schaye2015,Dave2019,Schaller2015,DiCintio2014,Tollet2016}. These studies motivate examining stellar mass and size jointly, but many report a DM fraction within a radius scaled to galaxy size, such as $R_e$ or the stellar half-mass radius. Such a fraction combines the mass profile with an aperture that itself changes with galaxy size.

We ask which stellar properties track the \emph{enclosed DM mass} at a sequence of fixed physical radii. Using the same physical apertures across galaxies removes the explicit dependence of the measurement radius on galaxy size. Extended rotation curves, globular-cluster kinematics, and combined stellar and H\,I dynamical analyses have provided such information over progressively wider radial ranges \citep{Lelli2016,Li2020,Alabi2016,Alabi2017,Brodie2014,Zhu2016,LiM872020,Yang2020,Yang2024,DiTeodoro2023,Yu2020,LeiMethod2026}. Here we use the 136-galaxy sample of Lei et al. (2026), which combines stellar kinematics with integrated H\,I spectra to constrain mass profiles from the central regions to tens of kiloparsecs \citep{Lei2026,LeiMethod2026}. The sample spans the local mass--size relation over $10^9$--$10^{11.5}\,M_\odot$.

Our central objective is to determine which stellar property retains an association with $M_{\rm DM}(<r)$ across fixed physical radii of 2--20 kpc after controlling for the covariance between stellar mass and size. We compare $M_*$, $R_e$, $M_*/R_e$, and effective stellar surface density, $\Sigma_{*,e}=M_*/(2\pi R_e^2)$. Rank-based partial correlations test whether $M_*/R_e$ remains associated with enclosed DM mass at fixed $M_*$ and whether $M_*$ retains an association at fixed $M_*/R_e$.

Empirical relations can also supply population estimates of halo structure. The universal rotation curve relates the typical kinematics of spirals to luminosity and radius \citep{Persic1996,Salucci2007}, while abundance matching relates stellar mass to the mass of the host halo \citep{Moster2013}. \citet{CardoneTortora2010} studied the relation among the stellar and DM masses within $R_e$ and $R_e$ itself. Here we use the fixed-aperture masses to estimate a continuous enclosed-mass profile and quantify how its normalization varies with either $\Ms$ or $\Ms/\Reff$.

\section{Data and analysis}\label{sec:data}

We use the 136-galaxy catalog published as Supplementary Data 1 by \citet{Lei2026}. Its stellar kinematics come from MaNGA and CALIFA integral-field observations, while H\,I constraints combine HI-MaNGA, archival measurements, and FAST observations \citep{Bundy2015,Westfall2019,Sanchez2012,Masters2019,Stark2021,Nan2011}. The sample spans stellar masses from approximately $10^9$ to $10^{11.5}\,M_\odot$ and was assembled to cover the local galaxy mass--size relation \citep{Shen2003,vanDerWel2014}. We take $\Ms$ from the catalog's global stellar-population estimate (\texttt{logMstar\_SED}), $\Reff$ from its tabulated effective radius, and $\Mdm(<r)$ from the reported dynamical mass decomposition at $r=2$, 5, 10, and 20 kpc. The underlying analysis allows a variable stellar mass-to-light scaling and jointly fits the stellar and H\,I kinematics; method tests on mock galaxies show improved outer DM-mass constraints relative to stellar kinematics alone \citep{Lei2026,LeiMethod2026,Yang2024}. We retain the 136 rows with finite values in all quantities used here.

We define the logarithm of the stellar mass-to-size ratio
\begin{equation}
  x_{M/R} \equiv \log_{10}\!\left[\frac{\Ms}{M_\odot}\right]
       - \log_{10}\!\left[\frac{\Reff}{\mathrm{kpc}}\right],
  \label{eq:mass-to-size}
\end{equation}
which is the logarithm of $\Ms/\Reff$ in units of $M_\odot\,\mathrm{kpc}^{-1}$. The population-based stellar mass is inferred from stellar light without using stellar velocities or velocity dispersions as dynamical mass constraints. It is distinct from the catalog's dynamical stellar mass within 30 kpc and is subject to IMF and mass-to-light-ratio systematics \citep{Salpeter1955,Zibetti2009,Conroy2013,Cappellari2012,ConroyVanDokkum2012}; the dynamical analysis in the source study allows its stellar mass normalization to vary. We calculate Spearman rank coefficients between each stellar quantity and $\log_{10}\Mdm(<r)$. For the conditional analysis, we rank-transform each variable and calculate the Pearson correlation between residuals after linear regression on the ranked control variable. Thus, $\rho_{\Mdm,x_{M/R}\,|\,\Ms}$ measures the association between $\Ms/\Reff$ and enclosed DM mass after controlling for stellar mass; $\rho_{\Mdm,\Ms\,|\,x_{M/R}}$ measures the converse. We estimate two-sided significance using the usual $t$ approximation for a partial correlation, with $N-3$ degrees of freedom. These partial-rank coefficients describe monotonic association and do not remove all possible confounding.

To compare Spearman coefficients measured on the same galaxies, we resample the galaxy rows jointly 10,000 times and report pointwise 95\% percentile intervals for differences in coefficients. These intervals quantify sampling variability conditional on the catalog estimates.

\section{Results}\label{sec:results}

\subsection{Uncontrolled correlations}

\begin{figure*}
  \centering
  \includegraphics[width=\textwidth]{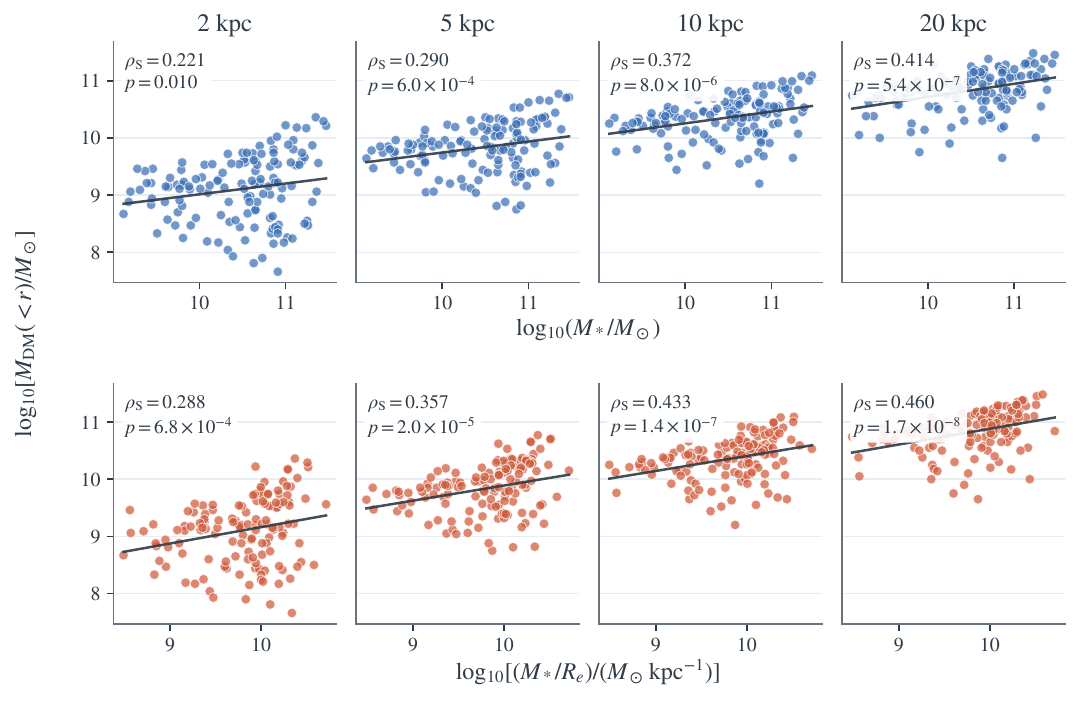}
  \caption{Uncontrolled correlations of enclosed dark matter mass in the 136-galaxy sample. The upper row shows stellar mass $M_*$, and the lower row shows the stellar mass-to-size ratio $M_*/R_e$; columns give fixed physical apertures of 2, 5, 10, and 20 kpc. The lines are ordinary least-squares fits in the displayed logarithmic coordinates. Each panel reports the Spearman coefficient and two-sided $p$-value. Among the four stellar quantities summarized in Table~\ref{tab:corr}, $M_*/R_e$ has the strongest univariate correlation at every aperture.}
  \label{fig:uncontrolled}
\end{figure*}

Figure~\ref{fig:uncontrolled} shows the two headline relations, while Table~\ref{tab:corr} summarizes the full set of uncontrolled tests. The $x_{M/R}$--$\Mdm(<r)$ correlation strengthens with radius. It is positive at every aperture, rising from $\rho_{\rm S}=0.288$ at 2 kpc to $0.460$ at 20 kpc. The latter corresponds to $p=1.7\times10^{-8}$. At 20 kpc, the corresponding coefficients are $0.414$ for $\Ms$ ($p=5.4\times10^{-7}$), $0.144$ for $\Reff$ ($p=0.095$), and $0.323$ for $\Sigma_{*,e}$ ($p=1.28\times10^{-4}$). Thus, among the four tested univariate stellar measures, $\Ms/\Reff$ has the strongest rank correlation with the enclosed DM mass.

The univariate coefficients for $\Reff$ alone range from 0.014 to 0.144. The observed advantage of $\Ms/\Reff$ over $\Ms$ is 0.046--0.067 in $\rho_{\rm S}$ across the four apertures. All four paired 95\% bootstrap intervals for this difference include zero (e.g., $[-0.039,0.137]$ at 20 kpc). Thus, the observed ordering and the conditional associations address different statistical questions.

The straight lines in the lower row of Figure~\ref{fig:uncontrolled} are ordinary least-squares fits of
\begin{equation}
  \log_{10}\!\left[\frac{\Mdm(<r)}{M_\odot}\right]
  = A_r + \beta_r (x_{M/R}-10).
  \label{eq:aperture-fit}
\end{equation}
At 2, 5, 10, and 20 kpc, respectively, the slopes $\beta_r$ are $0.286\pm0.099$, $0.264\pm0.073$, $0.262\pm0.060$, and $0.275\pm0.059$ (fit standard errors). The intercepts $A_r$ rise from 9.161 to 9.889, 10.405, and 10.881, while the residual scatter decreases from 0.559 to 0.409, 0.339, and 0.330 dex. Thus, the increase in Spearman correlation with aperture accompanies a decrease in scatter and little change in the fitted slopes.

We resample galaxies 20,000 times, keeping the four aperture measurements together for each galaxy. The pointwise 95\% bootstrap intervals for all six pairwise slope differences include zero. For example, $\beta_{20\,\mathrm{kpc}}-\beta_{2\,\mathrm{kpc}}=-0.011$ has an interval of $[-0.194,0.179]$. A fit with separate intercepts and a shared slope gives $\beta=0.272$ (95\% bootstrap interval $[0.160,0.389]$), corresponding to a factor of 1.21 in fitted DM mass for a factor of two in $M_*/R_e$. This fit describes the unconditioned relation in the sample.

\begin{deluxetable}{lcccc}
\tablecaption{Uncontrolled Spearman correlations with enclosed dark matter mass\label{tab:corr}}
\tablewidth{0pt}
\tablehead{\colhead{$r$ (kpc)} & \colhead{$M_*$} & \colhead{$R_e$} & \colhead{$M_*/R_e$} & \colhead{$\Sigma_{*,e}$}}
\startdata
2  & $0.221\;(0.0099)$ & $0.014\;(0.874)$ & $0.288\;(6.8\times10^{-4})$ & $0.251\;(0.0031)$ \\
5  & $0.290\;(6.0\times10^{-4})$ & $0.052\;(0.547)$ & $0.357\;(2.0\times10^{-5})$ & $0.279\;(9.9\times10^{-4})$ \\
10 & $0.372\;(8.0\times10^{-6})$ & $0.097\;(0.259)$ & $0.433\;(1.4\times10^{-7})$ & $0.317\;(1.7\times10^{-4})$ \\
20 & $0.414\;(5.4\times10^{-7})$ & $0.144\;(0.094)$ & $0.460\;(1.7\times10^{-8})$ & $0.323\;(1.3\times10^{-4})$ \\
\enddata
\tablecomments{Each entry gives Spearman $\rho_{\rm S}$ followed by its two-sided $p$-value in parentheses ($N=136$). Here $\Sigma_{*,e}=M_*/(2\pi R_e^2)$. Masses and radii are catalog values; the correlations use their logarithms.}
\end{deluxetable}

\subsection{Partial-rank tests}

The correlation with $\Ms/\Reff$ is weaker after controlling for $\Ms$ and remains positive at all four apertures. The partial Spearman coefficients between $x_{M/R}$ and $\Mdm(<r)$ at fixed $\Ms$ are 0.200, 0.221, 0.238, and 0.223 at 2, 5, 10, and 20 kpc, respectively. The residual association is therefore modest and approximately stable across the three largest apertures; the quoted significances are nominal and are not corrected for the multiple apertures.

\begin{figure*}
  \centering
  \includegraphics[width=\textwidth]{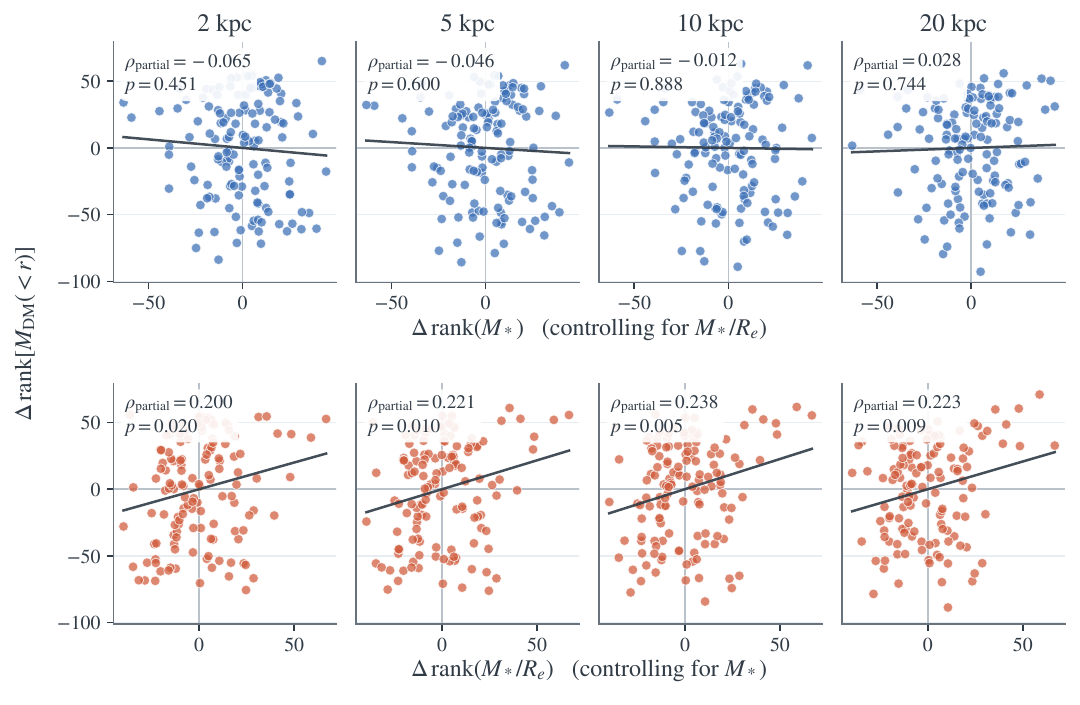}
  \caption{Partial-rank residuals for the two complementary tests. The top row shows $M_*$ versus enclosed dark matter mass at fixed $M_*/R_e$; the bottom row shows $M_*/R_e$ versus enclosed dark matter mass at fixed $M_*$. The control variable is indicated alongside the shared horizontal axis label in each row. Both axes show residuals after linear regression in rank space, denoted by $\Delta\,\mathrm{rank}$. Annotations give the partial-rank coefficient and its two-sided asymptotic $p$-value.}
  \label{fig:partial}
\end{figure*}

Figure~\ref{fig:partial} displays both residual-rank tests, and Table~\ref{tab:partial} also lists the conditional results for size and effective stellar surface density. In the complementary test, the partial coefficients between $\Ms$ and $\Mdm(<r)$ at fixed $x_{M/R}$ are $-0.065$, $-0.046$, $-0.012$, and $0.028$ over the same sequence of radii. The corresponding two-sided asymptotic $p$-values are 0.45, 0.60, 0.89, and 0.74. These values are consistent with no residual monotonic association. The partial correlations for $\Ms/\Reff$ at fixed $\Ms$ have nominal $p<0.05$ at every aperture ($p=0.020$, 0.010, 0.0054, and 0.0093, respectively). In this sample, the univariate stellar-mass correlation with enclosed DM mass is therefore largely shared with the dependence on $\Ms/\Reff$, whereas $\Ms/\Reff$ retains a positive residual association at fixed stellar mass. This conditional pattern is descriptive and should be confirmed with uncertainty propagation from the underlying dynamical-model posteriors.

\begin{deluxetable*}{lcccc}
\tablecaption{Partial-rank correlations with enclosed dark matter mass\label{tab:partial}}
\tablewidth{0pt}
\tablehead{\colhead{$r$ (kpc)} & \colhead{$M_*/R_e$ at fixed $M_*$} & \colhead{$M_*$ at fixed $M_*/R_e$} & \colhead{$R_e$ at fixed $M_*$} & \colhead{$\Sigma_{*,e}$ at fixed $M_*$}}
\startdata
2  & $0.200\;(0.020)$ & $-0.065\;(0.451)$ & $-0.151\;(0.080)$ & $0.167\;(0.053)$ \\
5  & $0.221\;(0.010)$ & $-0.046\;(0.600)$ & $-0.159\;(0.066)$ & $0.162\;(0.061)$ \\
10 & $0.238\;(0.0054)$ & $-0.012\;(0.888)$ & $-0.169\;(0.051)$ & $0.163\;(0.059)$ \\
20 & $0.223\;(0.0093)$ & $0.028\;(0.744)$ & $-0.142\;(0.100)$ & $0.147\;(0.089)$ \\
\enddata
\tablecomments{Each entry gives the partial-rank coefficient followed by its two-sided asymptotic $p$-value in parentheses ($N=136$). Partial coefficients are Pearson correlations of residuals after regressing the rank-transformed variables on the rank-transformed control variable; the $t$ approximation uses $N-3=133$ degrees of freedom. The first two columns are the complementary primary tests shown in Figure~\ref{fig:partial}; the final two give the corresponding results for effective radius and stellar surface density.}
\end{deluxetable*}

\subsection{Einasto templates for enclosed dark matter mass}
\label{sec:einasto}

We construct templates with stellar mass or the stellar mass-to-size ratio as the sole predictor. For each choice, we fit the four aperture masses in log space with equal weights, allowing one intercept per aperture and one shared exponent $\beta$ across apertures. Using $\Ms$ alone, the independently fitted exponents at 2, 5, 10, and 20 kpc are 0.189, 0.192, 0.206, and 0.232, respectively. Using $\Ms/\Reff$, they are 0.286, 0.264, 0.262, and 0.275. The shared exponents describe the marginal relations in this sample.

We then fit the four intercepts for each predictor with the logarithm of an enclosed Einasto mass profile \citep{Navarro2010}, using equal weights and fixing its shape parameter at $\alpha=0.18$. We define $r_{-2}$ as the radius at which the logarithmic density slope is $-2$, and write the cumulative shape normalized to 10 kpc as
\begin{equation}
  F(r) =
  \frac{P\!\left(3/\alpha,\, (2/\alpha)(r/r_{-2})^\alpha\right)}
       {P\!\left(3/\alpha,\, (2/\alpha)(10\,\mathrm{kpc}/r_{-2})^\alpha\right)} .
  \label{eq:einasto-shape}
\end{equation}
Here $P(a,z)$ is the regularized lower incomplete gamma function. The two fitted mass relations are
\begin{align}
\frac{{\Mdm}(<r)}{10^{10} M_\odot}
 &= (1.81^{+0.25}_{-0.24}) F(r)
 \left(\frac{\Ms}{10^{10} M_\odot}\right)^{0.205^{+0.096}_{-0.098}},
 \label{eq:einasto-mass}\\[3pt]
\frac{{\Mdm}(<r)}{10^{10} M_\odot}
 &= (2.57^{+0.43}_{-0.39}) F(r)
 \left(\frac{\Ms/\Reff}{Q_0}\right)^{0.272^{+0.117}_{-0.112}},
 \label{eq:einasto-ratio}
\end{align}
where $Q_0=10^{10}\,M_\odot\,\mathrm{kpc}^{-1}$. The common scale radius is $r_{-2}=46.7^{+23.9}_{-14.9}$ kpc. The quoted ranges are pointwise 95\% percentile intervals from 20,000 bootstrap resamples. Each draw retains all four masses for each selected galaxy and repeats both fitting steps. These intervals are conditional on the adopted Einasto shape and on the catalog mass estimates. The two mass normalizations refer to different predictor pivots.

The common scale radius follows from the fit construction. With the same complete sample and one exponent per predictor shared across apertures, each fitted log intercept equals the sample mean log DM mass at that aperture minus the same predictor-dependent offset. The mean log mass differences between apertures are therefore identical for the two templates, so both fits return the same $F(r)$. The separately fitted exponents give the direct check on how strongly the stellar dependence varies with aperture.

\begin{figure*}
  \centering
  \includegraphics[width=0.95\textwidth]{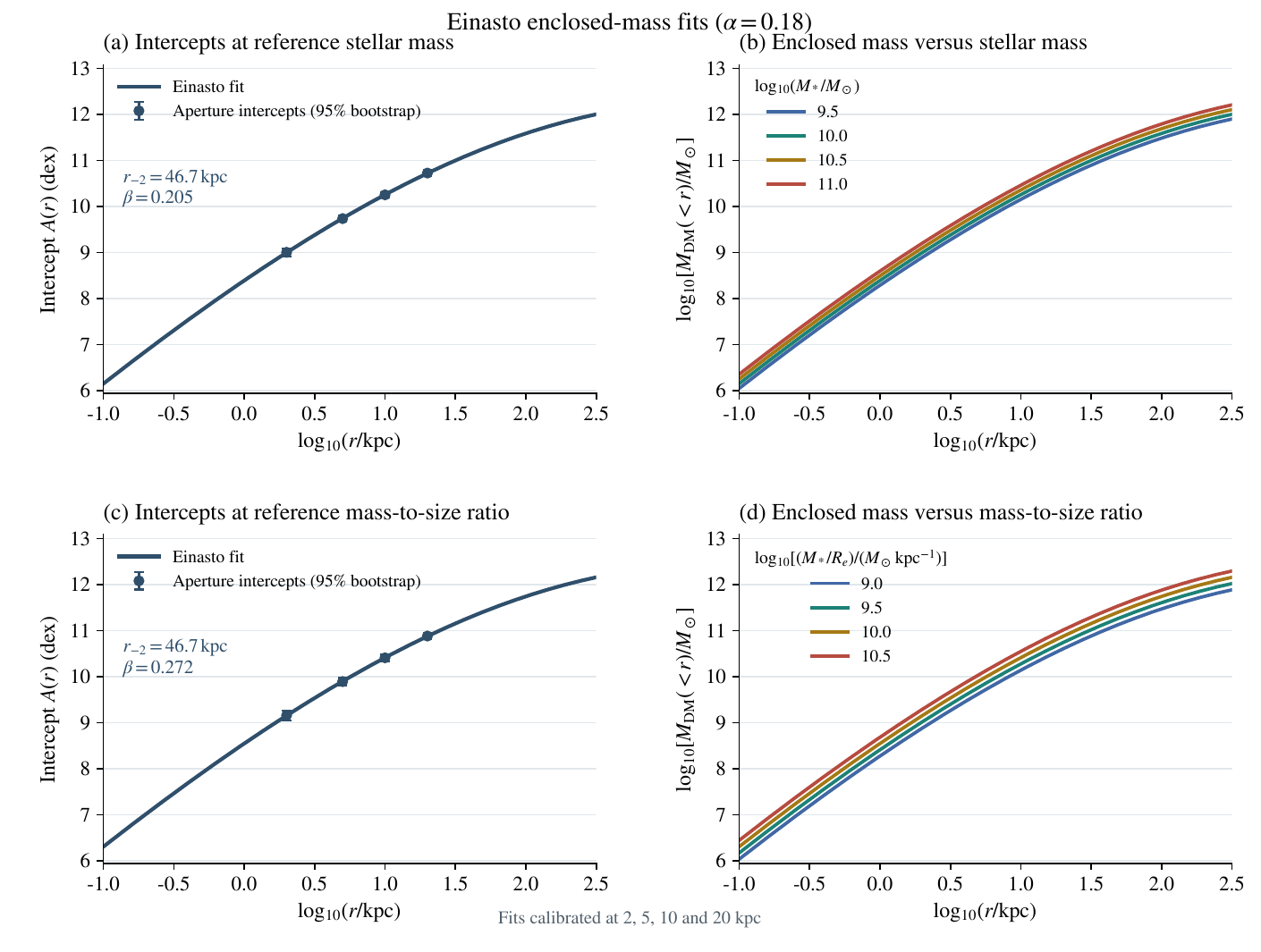}
  \caption{Einasto templates for the enclosed dark matter mass. The upper row uses stellar mass and the lower row uses the stellar mass-to-size ratio. Left panels show the fitted aperture intercepts at each predictor's reference value and their pointwise 95\% bootstrap intervals. Right panels show the enclosed mass curves for the predictor values listed in the legends. The curves are calibrated with the four points at 2, 5, 10, and 20 kpc.}
  \label{fig:einasto}
\end{figure*}

At each aperture we also compare the two log-linear predictors by leaving out each galaxy in turn and fitting to the other 135. The root-mean-square prediction errors for $\Ms$ alone are 0.569, 0.416, 0.344, and 0.331 dex. The corresponding errors for $\Ms/\Reff$ are 0.563, 0.412, 0.341, and 0.332 dex. Thus, the higher sample rank correlations for $\Ms/\Reff$ yield only small differences in individual prediction accuracy under log-linear fits.

\section{Discussion}\label{sec:discussion}

The ratio $\Ms/\Reff$ has units of mass per length. It combines stellar mass and size and does not describe the shape or concentration of the stellar distribution. For a homologous family of stellar mass profiles, the stellar potential scales as $\Phi_*(r)=(G\Ms/\Reff)\,\phi(r/\Reff)$, where $\phi$ is a dimensionless function for the adopted profile and geometry. Thus $G\Ms/\Reff$ sets the potential scale for a given dimensionless mass profile. At a fixed physical radius, galaxies of different sizes are compared at different $r/\Reff$; variations in stellar profile shape among galaxies further limit the interpretation. In a dark matter halo, a more concentrated stellar distribution can strengthen the inward response of the halo to baryonic assembly, potentially increasing $\Mdm(<r)$ at a fixed physical radius. A second possibility is that galaxies of different stellar sizes at a given stellar mass preferentially occupy haloes with different concentrations or assembly histories. Feedback can also modify the halo profile \citep{PostiFall2021,Schaye2015,Dave2019,Schaller2015,DiCintio2014,Tollet2016,Lovell2018}. These mechanisms motivate comparing the observed conditional trends with simulations at the same physical apertures. They do not specifically predict a dependence on the ratio $\Ms/\Reff$ alone.

At exactly fixed $\Ms$, an increase in $\Ms/\Reff$ is equivalent to a decrease in $\Reff$. Partial correlations obtained by separately ranking $\Ms/\Reff$, $\Reff$, and $\Sigma_{*,e}$ and then removing a linear trend in ranked $\Ms$ need not have identical magnitudes. Their differences therefore do not identify $\Ms/\Reff$ as a distinct physical degree of freedom at fixed stellar mass. Likewise, the weak residual association of $\Ms$ at fixed $\Ms/\Reff$ does not imply that stellar mass has no physical role.

The enclosed DM fraction adds a dependence on the total mass in the aperture: $f_{\rm DM}(<r)=\Mdm(<r)/M_{\rm tot}(<r)$. Even at fixed $\Mdm(<r)$, a larger enclosed stellar mass lowers $f_{\rm DM}$. A trend in fraction alone can therefore reflect changing baryonic mass as well as changing DM mass. Measurements within each galaxy's own $\Reff$ also sample different physical radii, so size trends in such apertures need not carry over to fixed apertures \citep{Tortora2010,Tortora2012,Lovell2018}.

The stellar-population mass and effective radius used here are not calculated from the velocities that constrain the dynamical mass. Nevertheless, the dynamical model uses the stellar light distribution and a fitted stellar mass normalization, so the inferred stellar and DM contributions can trade off. Published mock tests show that this degeneracy is stronger at small radii \citep{Lei2026,LeiMethod2026}; they do not establish how it affects the specific partial correlations reported here. The nominal $p$-values and the paired bootstrap intervals do not propagate joint dynamical uncertainties or account for tests across multiple apertures. The sample was selected to span the local mass--size relation and is not volume limited. Applying the same correlation analysis to intrinsic and recovered mass profiles of mock galaxies would directly test whether the modeling procedure changes the inferred correlation pattern.

The templates in Figure~\ref{fig:einasto} estimate the typical enclosed DM mass in log space for galaxies like those in this sample. Over the calibrated interval, the nearly constant exponent for $\Ms/\Reff$ summarizes how the normalization of the enclosed-mass relation varies across galaxies. The fitted Einasto scale radius lies beyond the largest aperture and depends on the assumed shape. For example, fixing $\alpha$ at 0.15 or 0.22 gives $r_{-2}\simeq76$ or 30 kpc, respectively, while the fitted mass at 10 kpc changes by about 1\%. The curves beyond the calibrated interval are model predictions.

The dependence of enclosed dark matter mass on galaxy size at fixed
stellar mass provides a benchmark for models of the inner gravitational
mass distribution. In cold dark matter (CDM) models, this dependence
can arise from variations in halo assembly and from the halo response
to baryonic contraction and feedback \citep{Schaller2015,Lovell2018}.
In self-interacting dark matter (SIDM) models, particle scattering
also transports heat within the halo, and the resulting inner density
profile depends on the baryonic potential and on whether the scattering
cross section varies with velocity \citep{Sameie2018,Despali2026}.
The same test can also be applied to the long-range coherent magnetic
fluctuation (LCMF) framework\citep{he2026} by expressing its predicted additional
gravitational acceleration as the enclosed mass that would be inferred
from a Newtonian dynamical analysis. Comparing the strength and radial
variation of the size dependence over the same 2--20~kpc apertures
would show whether these models make distinguishable predictions for
the observed galaxy population.

\begin{acknowledgments}
Z. C. He is supported by the National Natural Science Foundation of China (Grant Nos. 12633004, 12192220, 12192221) and the National SKA Program of China (No. 2025SKA0130100). We thank \citet{Lei2026} for publicly releasing the measurements for the
136 galaxies analyzed here in their Supplementary Data 1.
\end{acknowledgments}


\begin{thebibliography}{}

\bibitem[Alabi et al.(2016)]{Alabi2016} Alabi, A. B., Forbes, D. A., Romanowsky, A. J., et al. 2016, MNRAS, 460, 3838
\bibitem[Alabi et al.(2017)]{Alabi2017} Alabi, A. B., Forbes, D. A., Romanowsky, A. J., et al. 2017, MNRAS, 468, 3949
\bibitem[Auger et al.(2010)]{Auger2010} Auger, M. W., Treu, T., Bolton, A. S., et al. 2010, ApJ, 724, 511
\bibitem[Brodie et al.(2014)]{Brodie2014} Brodie, J. P., Romanowsky, A. J., Strader, J., et al. 2014, ApJ, 796, 52
\bibitem[Bundy et al.(2015)]{Bundy2015} Bundy, K., Bershady, M. A., Law, D. R., et al. 2015, ApJ, 798, 7

\bibitem[Cappellari(2008)]{Cappellari2008} Cappellari, M. 2008, MNRAS, 390, 71
\bibitem[Cappellari et al.(2011)]{Cappellari2011} Cappellari, M., Emsellem, E., Krajnovi\'c, D., et al. 2011, MNRAS, 413, 813
\bibitem[Cappellari et al.(2012)]{Cappellari2012} Cappellari, M., McDermid, R. M., Alatalo, K., et al. 2012, Nature, 484, 485
\bibitem[Cappellari et al.(2013)]{Cappellari2013} Cappellari, M., Scott, N., Alatalo, K., et al. 2013, MNRAS, 432, 1709
\bibitem[Cappellari et al.(2015)]{Cappellari2015} Cappellari, M., Romanowsky, A. J., Brodie, J. P., et al. 2015, ApJ, 804, L21
\bibitem[Cardone \& Tortora(2010)]{CardoneTortora2010} Cardone, V. F., \& Tortora, C. 2010, MNRAS, 409, 1570
\bibitem[Conroy(2013)]{Conroy2013} Conroy, C. 2013, ARA\&A, 51, 393
\bibitem[Conroy \& van Dokkum(2012)]{ConroyVanDokkum2012} Conroy, C., \& van Dokkum, P. G. 2012, ApJ, 760, 71

\bibitem[Dav\'e et al.(2019)]{Dave2019} Dav\'e, R., Angl\'es-Alc\'azar, D., Narayanan, D., et al. 2019, MNRAS, 486, 2827
\bibitem[Despali et al.(2026)]{Despali2026}
Despali, G., Giocoli, C., Moscardini, L., et al. 2026, A\&A, 708, A47,
doi:10.1051/0004-6361/202558686
\bibitem[Di Cintio et al.(2014)]{DiCintio2014} Di Cintio, A., Brook, C. B., Dutton, A. A., et al. 2014, MNRAS, 441, 2986
\bibitem[Di Teodoro et al.(2023)]{DiTeodoro2023} Di Teodoro, E. M., Posti, L., Fall, S. M., et al. 2023, MNRAS, 518, 6340
\bibitem[Flores \& Primack(1994)]{FloresPrimack1994} Flores, R. A., \& Primack, J. R. 1994, ApJ, 427, L1
\bibitem[{Z. He {et~al.}(2026)He, Xu, Wang, Zhang, \& Yunlong}]{he2026}
He, Z., Xu, S., Wang, B., Zhang, X., \& Yunlong, Z. 2026, Milky Way Rotation
  Curve from Long-Range Coherent Magnetic Fluctuations,, ChinaXiv preprint,
  ChinaXiv:202611.00014, doi:10.12074/202611.00014
\bibitem[Jin et al.(2020)]{Jin2020} Jin, Y., Zhu, L., Long, R. J., et al. 2020, MNRAS, 491, 1690

\bibitem[Lei et al.(2026a)]{LeiMethod2026} Lei, Y., Yang, M., \& Zhu, L. 2026, A\&A, doi:10.1051/0004-6361/202658925
\bibitem[Lei et al.(2026b)]{Lei2026} Lei, Y., Zhu, L., Yang, M., et al. 2026, Nature Astronomy, doi:10.1038/s41550-026-03017-y
\bibitem[Lelli et al.(2016)]{Lelli2016} Lelli, F., McGaugh, S. S., \& Schombert, J. M. 2016, AJ, 152, 157
\bibitem[Li et al.(2020a)]{Li2020} Li, P., Lelli, F., McGaugh, S., \& Schombert, J. 2020, ApJS, 247, 31
\bibitem[Li et al.(2020b)]{LiM872020} Li, C., Zhu, L., Long, R. J., et al. 2020, MNRAS, 492, 2775
\bibitem[Lovell et al.(2018)]{Lovell2018} Lovell, M. R., Pillepich, A., Genel, S., et al. 2018, MNRAS, 481, 1950

\bibitem[Masters et al.(2019)]{Masters2019} Masters, K. L., Stark, D. V., Pace, Z. J., et al. 2019, MNRAS, 488, 3396
\bibitem[Moore(1994)]{Moore1994} Moore, B. 1994, Nature, 370, 629
\bibitem[Moster et al.(2013)]{Moster2013} Moster, B. P., Naab, T., \& White, S. D. M. 2013, MNRAS, 428, 3121
\bibitem[Nan et al.(2011)]{Nan2011} Nan, R., Li, D., Jin, C., et al. 2011, International Journal of Modern Physics D, 20, 989
\bibitem[Napolitano et al.(2010)]{Napolitano2010} Napolitano, N. R., Romanowsky, A. J., \& Tortora, C. 2010, MNRAS, 405, 2351
\bibitem[Navarro et al.(2010)]{Navarro2010} Navarro, J. F., Ludlow, A., Springel, V., et al. 2010, MNRAS, 402, 21
\bibitem[Oh et al.(2011)]{Oh2011} Oh, S.-H., de Blok, W. J. G., Brinks, E., et al. 2011, AJ, 141, 193

\bibitem[Persic et al.(1996)]{Persic1996} Persic, M., Salucci, P., \& Stel, F. 1996, MNRAS, 281, 27
\bibitem[Pillepich et al.(2018)]{Pillepich2018} Pillepich, A., Springel, V., Nelson, D., et al. 2018, MNRAS, 473, 4077
\bibitem[Posti \& Fall(2021)]{PostiFall2021} Posti, L., \& Fall, S. M. 2021, A\&A, 649, A119
\bibitem[Salpeter(1955)]{Salpeter1955} Salpeter, E. E. 1955, ApJ, 121, 161
\bibitem[Salucci et al.(2007)]{Salucci2007} Salucci, P., Lapi, A., Tonini, C., et al. 2007, MNRAS, 378, 41
\bibitem[S\'anchez et al.(2012)]{Sanchez2012} S\'anchez, S. F., Kennicutt, R. C., Gil de Paz, A., et al. 2012, A\&A, 538, A8
\bibitem[Santucci et al.(2022)]{Santucci2022} Santucci, G., Brough, S., van de Sande, J., et al. 2022, ApJ, 930, 153
\bibitem[Sameie et al.(2018)]{Sameie2018}
Sameie, O., Creasey, P., Yu, H.-B., et al. 2018, MNRAS, 479, 359,
doi:10.1093/mnras/sty1516
\bibitem[Schaller et al.(2015)]{Schaller2015} Schaller, M., Frenk, C. S., Bower, R. G., et al. 2015, MNRAS, 451, 1247
\bibitem[Schaye et al.(2015)]{Schaye2015} Schaye, J., Crain, R. A., Bower, R. G., et al. 2015, MNRAS, 446, 521
\bibitem[Shen et al.(2003)]{Shen2003} Shen, S., Mo, H. J., White, S. D. M., et al. 2003, MNRAS, 343, 978
\bibitem[Sofue \& Rubin(2001)]{SofueRubin2001} Sofue, Y., \& Rubin, V. 2001, ARA\&A, 39, 137
\bibitem[Stark et al.(2021)]{Stark2021} Stark, D. V., Masters, K. L., Bundy, K. A., et al. 2021, MNRAS, 503, 1345

\bibitem[Tollet et al.(2016)]{Tollet2016} Tollet, E., Macci\`o, A. V., Dutton, A. A., et al. 2016, MNRAS, 456, 3542
\bibitem[Tortora et al.(2010)]{Tortora2010} Tortora, C., Napolitano, N. R., Romanowsky, A. J., \& Jetzer, P. 2010, ApJL, 721, L1
\bibitem[Tortora et al.(2012)]{Tortora2012} Tortora, C., La Barbera, F., Napolitano, N. R., et al. 2012, MNRAS, 425, 577
\bibitem[van der Wel et al.(2014)]{vanDerWel2014} van der Wel, A., Franx, M., van Dokkum, P. G., et al. 2014, ApJ, 788, 28
\bibitem[Westfall et al.(2019)]{Westfall2019} Westfall, K. B., Bershady, M. A., Greene, J. E., et al. 2019, AJ, 158, 231
\bibitem[Yang et al.(2020)]{Yang2020} Yang, M., Zhu, L., Weijmans, A.-M., et al. 2020, MNRAS, 491, 4221
\bibitem[Yang et al.(2024)]{Yang2024} Yang, M., Zhu, L., Lei, Y., et al. 2024, MNRAS, 528, 5295
\bibitem[Yu et al.(2020)]{Yu2020} Yu, N., Ho, L. C., \& Wang, J. 2020, ApJ, 898, 102
\bibitem[Zhu et al.(2016)]{Zhu2016} Zhu, L., Romanowsky, A. J., van de Ven, G., et al. 2016, MNRAS, 462, 4001
\bibitem[Zhu et al.(2024)]{Zhu2024} Zhu, K., Lu, S., Cappellari, M., et al. 2024, MNRAS, 527, 706
\bibitem[Zibetti et al.(2009)]{Zibetti2009} Zibetti, S., Charlot, S., \& Rix, H.-W. 2009, MNRAS, 400, 1181

\end{thebibliography}
\end{document}